\documentclass[reprint,nofootinbib,amsmath,amssymb,aps,prd]{revtex4-2}

\usepackage{graphicx}
\usepackage{geometry}
\usepackage[english]{babel}
\usepackage{amsmath}
\usepackage{physics}
\usepackage{tensor}
\usepackage{hyperref} 
\usepackage{cleveref}
\usepackage{amsfonts}
\usepackage{comment}
\usepackage{mathtools}

\usepackage{soul} 
\setstcolor{cyan} 

\usepackage{dcolumn} 
\usepackage{bm}      
\usepackage{amssymb} 
\usepackage{mathrsfs}

\usepackage{xcolor}
\usepackage[dvipsnames]{xcolor}
\usepackage{soul}
\setstcolor{blue}

\usepackage{orcidlink}
\newcommand{\Say}[1]{``#1''}

\usepackage{phfcc}

\begin{document}
\preprint{APS/123-QED}
\title{Black hole thermodynamics from generalized boundary terms in $f(R)$ gravity}

\author{Federico Scali\orcidlink{0009-0004-0637-561X}}
\email{federico.scali@ufes.br}
\affiliation{Nucleo Cosmo-Ufes, Universidade Federal do Espírito Santo (UFES), Av.\ Fernando Ferrari, 514, 29075-910, Vitória–ES, Brazil}
\affiliation{PPGCosmo, Universidade Federal do Espírito Santo (UFES), Av.\ Fernando Ferrari, 514, 29075-910, Vitória–ES, Brazil}

\author{Sergio Luigi Cacciatori\orcidlink{0000-0002-4167-9123}}
\email{sergio.cacciatori@uninsubria.it}
\affiliation{Department of Science and High Technology, Università dell'Insubria, Via Valleggio 11, Como, 22100, Italy.}
\affiliation{INFN section Milan, Via Celoria 16, 20133 Milan, Italy}
\affiliation{Como Lake Centre for AstroPhysics (CLAP), DiSAT, Università dell’Insubria, Via Valleggio 11, 22100 Como, Italy}

\author{Matteo Galaverni\orcidlink{0000-0002-5247-9733}}
\email{mgalaverni@specola.va}
\affiliation{Vatican Observatory, V-00120, Vatican City State}
\affiliation{INAF/OAS Bologna, via Gobetti 101, I-40129 Bologna, Italy}
\affiliation{INFN, Sezione di Bologna, via Irnerio 46, 40126 Bologna, Italy}

\author{Gabriele Gionti, S.J.\orcidlink{0000-0002-0424-0648}}
\email{ggionti@specola.va}
\affiliation{Vatican Observatory, V-00120, Vatican City State}
\affiliation{INFN, Laboratori Nazionali di Frascati, Via E. Fermi 40, 00044 Frascati, Italy.}

\author{Orlando Luongo\orcidlink{0000-0001-7909-3577}}
\email{orlando.luongo@unicam.it}
\affiliation{Università di Camerino, Via Madonna delle Carceri, Camerino, 62032, Italy.}
\affiliation{INAF - Osservatorio Astronomico di Brera, Milano, Italy.}
\affiliation{Istituto Nazionale di Fisica Nucleare, Sezione di Perugia, Perugia, 06123, Italy.}
\affiliation{Department of Nanoscale Science and Engineering, University at Albany SUNY, Albany, NY 12222, USA.}
\affiliation{Al-Farabi Kazakh National University, Al-Farabi av. 71, 050040 Almaty, Kazakhstan.}


\begin{abstract}
We investigate black hole thermodynamics in $f(R)$ gravity, in the presence of generalized Gibbons-Hawking-York boundary terms associated with nonstandard boundary conditions on the scalar curvature. Focusing on the Euclidean Schwarzschild solution, we consider a power law relation between variations of the scalar curvature and of the trace of the extrinsic curvature at the boundary. We compute the corresponding on shell Euclidean action and derive free energy, internal energy and entropy after background subtraction. For boundary condition exponents larger than $-1$, the additional contributions vanish as the boundary is moved to spatial infinity and the standard $f(R)$ thermodynamic relations, including Wald's entropy, are recovered. For exponents smaller than $-1$, the generalized contributions become divergent in the asymptotic limit. The limiting case with the exponent exactly equal to $-1$ is qualitatively different and yields finite, nonvanishing corrections to all thermodynamic quantities, which can be expressed through a Laplace-type transform of the gravitational Lagrangian. For a power law extension of the Einstein-Hilbert action, these corrections reduce to a common multiplicative factor. The resulting entropy differs from the standard Wald expression, highlighting the nontrivial role of boundary conditions in the Euclidean formulation of black hole thermodynamics. Whether such difference is hiding physical insights or motivates the exclusion of the generalized conditions remains a problematic point which is discussed in the conclusions.
\end{abstract}

\maketitle

\section{Introduction}
A particle crossing the horizon of a black hole (BH) cannot reverse its path. Therefore, the event can be effectively understood as an irreversible process occurring within the BH, reinterpreted as a thermodynamic system \cite{Witten2024IntroductionBHThermo}. This observation is due to Bekenstein, whose pioneering idea in 1973 assigned a BH entropy, proportional to the horizon area \cite{Bekenstein1973}. One year later, Hawking confirmed Bekenstein's idea by postulating near-horizon particle production and consequent evaporation of a BH \cite{Hawking1975ParticleCreation}. This would have confirmed the second law of thermodynamics also in the case of long wavelength photons absorption from the BH \cite{Witten2024IntroductionBHThermo}.

What BH entropy effectively measures is still matter of debate to date \cite{Witten2024IntroductionBHThermo}. Bekenstein's original idea was that the entropy would count all the different ways in which the BH could have formed. However, the current interpretation rather deals with counting the number of quantum mechanical microstates associated with a BH \cite{Witten2024IntroductionBHThermo,Almheiri2021}, in close analogy to standard quantum field theory. 

In this view, despite its classical \Say{simplicity} \cite{Witten2024IntroductionBHThermo,Carter1971}, a BH would hide an enormous number of quantum microstates. Such number would be proportional to  $e^\frac{A_h}{4G}$ \cite{Witten2024IntroductionBHThermo}, with $A_h$ being the horizon area.

Since BHs probably constitute the most promising environments to investigate gravity in the strong field regime, explaining such possible multitude of quantum microstates has been elected as one of the central challenges of fundamental quantum gravity theories \cite{Maldacena1996BHinString, Perez2017BHinLoop}. It is also worth mentioning that the entropy could alternatively be a measure of a BH classical symmetry \cite{Cacciatori2000winftyalgebras} and, therefore, its origin appears of utmost importance for both classical and quantum gravity. 

Even though there is no definitive answer to what BH entropy measures, the predictions of BH thermodynamics can be used to test extended and/or modified theories of gravity, alternative to  general relativity (GR) \cite{Saridakis2021ModifiedGravity}. These especially include the somewhat privileged case of higher derivative theories, in which the Einstein-Hilbert Lagrangian is corrected by the addition of higher order curvature invariants. Such theories are also motivated by radiative corrections to the effective action of gravity in strong field regimes \cite{Percacci2017}.

In this context, a very important result has been presented by Wald  \cite{Wald1993black,Iyer1994some,Iyer1995Comparison}, who provided a general expression for BH entropy in any metric theory with diffeomorphism-invariant Lagrangian. Specifically, the entropy is given as the integral over the bifurcation surface of the co-dimension two Noether charge associated with the horizon Killing vector field. This is generally referred to as the Noether charge approach to the calculation of BH entropy \cite{Wald1993black}.

Despite the generality of Noether charge approach, the canonical route to the computation of the BH entropy and all the thermodynamic laws remains the so-called Euclidean approach \cite{Witten2024IntroductionBHThermo}. This encompasses finding the partition function of the system $\sim e^{-S_E|_{BH}}$, after a suitable definition of the gravitational Euclidean action on-shell with respect to the BH solution, $S_E|_{BH}$. The latter would be the zeroth order expansion around the classical BH solution of the gravitational path integral \cite{Witten2024IntroductionBHThermo}. Such procedure is more directly linked to physics and highlights the importance of a proper definition of the Euclidean action. 

From the viewpoint of the dynamical equations, the latter is always defined up to boundary contributions. However, surface terms can be fixed by physical and mathematical requirements  enforced at the spacetime boundary. 

Even in the GR case, if spacetime has a boundary, the need of a stationary Einstein-Hilbert action over the solutions of the Einstein equations requires fixing possible boundary contributions to the so-called Gibbons-Hawking-York (GHY) boundary term \cite{York1972,Gibbons1977,Dyer2008}. More precisely, the GHY term allows a well-posed stationary action principle with only the metric provided as boundary condition, hence without restricting the space of solutions. As argued in \cite{Dyer2008}, the same problem occurs in higher-derivative theories, albeit the solution appears more complicated. The reason is that higher order curvature invariants effectively introduce additional gravitational degrees of freedom that must be fixed on the spacetime boundary, to have a well-posed action principle. Since these degrees of freedom are not automatically encoded in dynamical fields, in principle there is no natural set of boundary conditions. The GHY term needed in the action strongly depends on this choice; therefore, the challenge is finding the most general set of boundary conditions compatible with the existence of a GHY term and, as a consequence, a well-posed action principle.

These aspects have been extensively discussed in a previous work \cite{Scali2026GeneralizedGHY} where, after framing the problem in the general context of higher derivative theories, the $f(R)$ case was considered \cite{Saridakis2021ModifiedGravity,Clifton2012ModifiedGravity, Capozziello2010, DeLaurenties2011ExtendedTheoriesGravity, DeLaurenties2009BirdEyeView, Amendola_Tsujikawa2010, DeFelice2010, Sotiriou2010, Nojiri2011, Nojiri2017}. There, the field equations were derived from the variation of the $f(R)$ action, showing the need of additional boundary conditions other than fixing the metric, and the typical case in which the scalar curvature is further assigned on the boundary, $\delta R|_{\partial \mathcal{M}} = 0$, was reviewed. In that work, two conditions which encompass but generalize the typical case were proposed \cite{Scali2026GeneralizedGHY}, i.e. $\text{a)}\,  \delta R|_{\partial \mathcal{M}} = \alpha K^r \delta K,\,\,\,\, \alpha = \alpha(y^a),r \in \mathbb{R}$, and $\text{b)}\,\delta R|_{\partial \mathcal{M}} = g(K) \delta K$, with $g(K)$ everywhere analytic, 
in which the quantity $K$ is the trace of the extrinsic curvature of the boundary, with internal coordinates $y^a$. The corresponding GHY terms were explicitly computed, showing that the action principle is well posed even in these more general cases. Primarily, the results found in \cite{Scali2026GeneralizedGHY} are important because they open access to a larger space of solutions for $f(R)$ gravity, as they allow more general variations. A detailed analysis of consistent boundary conditions of the Dirichlet, Neumann and mixed type was conducted in \cite{Khodabakhshi2018}, using the mapping to scalar-tensor theory of $f(R)$ gravity. After expressing the boundary variation of the scalar-tensor bulk action in canonical variables, the authors find the GHY terms corresponding to vanishing boundary variations of the metric and the scalar (Dirichlet), of their conjugate momenta (Neumann) and to mixed conditions. In \cite{Khodabakhshi2020}, the authors study BH thermodynamics with the different GHY terms - in the Euclidean approach - and show that Wald's result is preserved by those different types of boundary conditions. In this work, the generalized conditions mentioned above are employed without resorting to the scalar-tensor representation; hence, they cannot be immediately framed within the Dirichlet, Neumann or mixed categories. Alas, if the defining equation on the $f(R)$-scalar is employed, $\phi = f'(R)$, together with the expressions for the conjugate momenta \cite{Khodabakhshi2018}, the generalized conditions on $\delta R|_{\partial \mathcal{M}}$ imply that the variation of $\phi$ is proportional to the variation of its conjugate momentum. Together with the vanishing of $\delta g_{\mu\nu}|_\mathcal{\partial M}$, this relation defines a different surface in the phase space of boundary variations, with respect to \cite{Khodabakhshi2018}. That said, a thorough analysis of the conditions found in \cite{Scali2026GeneralizedGHY} within the scalar-tensor representation is left to forthcoming work.

Motivated by these considerations, in this work we investigate how the generalized GHY boundary terms found in \cite{Scali2026GeneralizedGHY} affect Euclidean BH thermodynamics in $f(R)$ gravity. We focus on the Schwarzschild geometry, which provides the simplest arena in which the role of the boundary sector can be isolated, without introducing additional complications associated with rotation or matter fields. Considering for simplicity the generalized power law boundary condition, we evaluate the corresponding Euclidean action on shell, perform the standard background subtraction with respect to the asymptotically flat reference geometry and derive the associated free energy, internal energy and entropy. Our analysis shows that the asymptotic behavior of the thermodynamic corrections significantly depends upon the exponent $r$ characterizing the boundary condition. More precisely, for $r>-1$, the additional boundary contributions vanish when the boundary surface is taken to spatial infinity, and the standard $f(R)$ thermodynamic relations are recovered. For $r<-1$, the generalized contributions exhibit a divergent asymptotic behavior - e.g.\ for polynomial gravitational Lagrangians - indicating that this sector requires a separate treatment. Last but not least, the peculiar case $r=-1$ is qualitatively different since it gives rise to finite, nonvanishing corrections to the Euclidean thermodynamic quantities, which can be expressed in terms of a Laplace-type transform of the function $f(R)$. We further illustrate this result for a power law deformation of the Einstein-Hilbert action, for which the corrections reduce to a common multiplicative factor. Particular attention is devoted to the comparison with Wald's Noether-charge entropy, since the $r=-1$ sector provides the only finite nontrivial modifications and therefore raises the question concerning their physical interpretation.

The paper is organized as follows. In Sec.~\ref{sec: General relativity}, we review the Euclidean derivation of Schwarzschild thermodynamics in general relativity. In Sec.~\ref{sec: $f(R)$ gravity}, we extend the discussion to $f(R)$ gravity. In Sec.~\ref{sec: More general GHY terms}, we introduce the generalized power law boundary condition and derive the corresponding Euclidean action and thermodynamic quantities, treating separately the different ranges of the exponent $r$. In Sec.~\ref{sec: An explicit example}, we specialize the general results to a power law extension of the Einstein-Hilbert Lagrangian. Finally, in Sec.~\ref{sec: Discussion and perspectives}, we discuss the results and the interpretation of the modifications induced in the thermodynamic quantities.

\section{General relativity}
\label{sec: General relativity}
The complete gravitational action in GR is \cite{Poisson2009} ($k = 8 \pi G$)
\begin{equation}
    S_G= \frac{1}{2k}\int_\mathcal{M}d^4x \sqrt{-g}R +\frac{1}{k}\int_\mathcal{\partial M} d^3y \sqrt{h} K,
    \label{eq: complete gravitational action in GR}
\end{equation}
the first term being the usual Einstein-Hilbert action and the second being the GHY boundary term. The Euclidean action is now needed to compute the partition function for the Schwarzschild solution. In Euclidean time ($t \to i\tau$) the latter reads 
\begin{equation}
    ds^2 = \left(1-\frac{2MG}{\mathfrak{r}}\right) d\tau^2  + \frac{1}{\left(1-\frac{2MG}{\mathfrak{r}}\right)}d\mathfrak{r}^2 + \mathfrak{r}^2 d\Omega^2.
\end{equation}
This is isomorphic to $\mathbb{R}^2\times S^2$, hence perfectly smooth, if $\tau$ is periodic with period $\beta = 8\pi GM$ \cite{Witten2024IntroductionBHThermo}. In particular, such choice of period avoids a conical singularity at the origin of the polar coordinates in the $\mathbb{R}^2$ sector. 

Since for Schwarzschild $R = 0$, only the GHY term contributes to the Euclidean action. Also, notice that Schwarzschild solution is non compact but has no finite boundary. The typical procedure is thus to place a cutoff in the non compact variable, $\mathfrak{r} < \mathcal{R}$, evaluate the GHY term and then take the limit $\mathcal{R} \to \infty$ \cite{Witten2024IntroductionBHThermo}.

With this choice, the vector normal to the boundary surface is $n = \sqrt{1-\frac{2MG}{\mathfrak{r}}}\partial_\mathfrak{r}$ and the trace of the extrinsic curvature reads 
\begin{equation}
    K = (\partial_\mu n^\mu + \Gamma^\mu_{\mu \rho} n^\rho)|_{\mathfrak{r} = \mathcal{R}} = \frac{1}{\sqrt{1-\frac{2MG}{\mathcal{R}}}}\left(\frac{2}{\mathcal{R}}-\frac{3MG}{\mathcal{R}^2}\right).
    \label{eq: extrinsic curvature for r = R boundary in Schwarzschild}
\end{equation}
The contribution to the Euclidean action therefore is 
\begin{equation}
\begin{aligned}
    S_E^{Sch} &= -\frac{1}{k}\int_\mathcal{\partial M} d\tau d\theta d\varphi \mathcal{R}^2\sin(\theta)\left(\frac{2}{\mathcal{R}} - \frac{3M G}{\mathcal{R}^2}\right) \\&= -\frac{4\pi \beta}{k}(2\mathcal{R} - 3 MG).
    \label{eq: Schwarzschild contribution to the Euclidean action}
    \end{aligned}
\end{equation}
In the limit $\mathcal{R} \to \infty$ this is divergent, showing that the choice of GHY in (\ref{eq: complete gravitational action in GR}) is not complete. To solve the issue, notice that for $\mathcal{R} \to \infty$ the Euclidean Schwarzschild solution approaches $\mathbb{R}^3\times S^1$ in spatial polar coordinates. Here the $\mathfrak{r} = \mathcal{R}$ boundary surface has $n_0 = \partial_\mathfrak{r}$ and 
\begin{equation}
    K_0 = (\Gamma_0)^\mu_{\mu \rho} n_0^\rho|_{\mathfrak{r} = \mathcal{R}}  = \frac{2}{\mathcal{R}};
    \label{eq: extrinsic curvature for r = R boundary in R2 x S2}
\end{equation}
therefore, the contribution to the Euclidean action $S_E^0$ would also diverge like $\mathcal{R}$ in the limit $\mathcal{R}\to \infty$. As for the energy in QFT \cite{weinberg1995} or the ADM mass \cite{Poisson2009}, it is then natural to regularize the Euclidean action by subtracting the $\mathbb{R}^3\times S^1$ contribution, which plays the role of vacuum state. To do so, notice that the $\mathfrak{r} = \mathcal{R}$ surface has the same geometry both in the Euclidean Schwarzschild manifold and in $\mathbb{R}^3\times S^1$ if $S^1$ has circumference $8\pi G\sqrt{1-\frac{2MG}{\mathcal{R}}}$. In other words, the line element of $\mathbb{R}^3\times S^1$ should read
\begin{equation}
    ds^2_0 = d\tau_0^2 + d\mathfrak{r}^2 + \mathfrak{r}^2d\Omega^2, 
\end{equation}
with $\tau_0 = \sqrt{1-\frac{2MG}{\mathcal{R}}}\tau$. The vacuum contribution to the Euclidean action then reads 
\begin{equation}
    S_E^0 = -\frac{1}{k}\int_\mathcal{\partial M} d\tau_0d\theta d\varphi \mathcal{R}^2\sin(\theta) \frac{2}{\mathcal{R}} = \frac{8\pi \mathcal{R} \beta}{k}\sqrt{1-\frac{2M G }{\mathcal{R}}},
\end{equation}
which subtracted from Eq.\ (\ref{eq: Schwarzschild contribution to the Euclidean action}) gives, in the large $\mathcal{R}$ limit
\begin{equation}
\begin{aligned}
    S_E &= S_E^{Sch} - S_E^0 \\&=  \frac{1}{k}\left(8\pi \mathcal{R} \beta - 8\pi MG\beta - 8\pi \beta\mathcal{R} + 12\pi MG \beta \right) =  \frac{\beta^2}{2k}.
    \end{aligned}
    \label{eq: Euclidean action for Schwarzschild in GR}
\end{equation}

By defining the classical partition function $Z = e^{-S_E}$, the thermodynamic quantities follow \cite{Dyer2008,Witten2024IntroductionBHThermo}
\begin{equation}
    \begin{aligned}
        &F = -\frac{1}{\beta}\ln{e^{-S_E}} = \frac{\beta}{2k},\\
        &E = F + \beta \frac{\partial F}{\partial \beta} = \frac{\beta}{k},\\
        &\mathcal{S} = \beta^2 \frac{\partial F}{\partial \beta} = \frac{\beta^2}{2k},
    \end{aligned}
    \label{eq: thermodynamic quantities for Schwarzschild in GR}
\end{equation}
where $F$ is the free energy, $E$ is the internal energy and $\mathcal{S}$ is the entropy of the BH system. Moreover, by computing the horizon area ($\mathfrak{r} = 2MG,\, \tau = \text{const}$, $\gamma$ induced metric)
\begin{equation}
    A_h \equiv \int d^2z \sqrt{\gamma} = 4 \pi (2MG)^2 = \frac{\beta^2}{4\pi},
\end{equation}
one can verify the most famous area law $\mathcal{S} = \frac{A_h}{4G}$.

\section{$f(R)$ gravity}
\label{sec: $f(R)$ gravity}
In $f(R)$ gravity, the boundary euclidean action corresponding to the usual boundary condition $\delta R|_\mathcal{\partial M} = 0$ reads \cite{Scali2026GeneralizedGHY}
\begin{equation}
    S_E^f = -\frac{1}{k} \int_\mathcal{\partial M}d^3y \sqrt{h}f'(R)(K-K_0),
\end{equation}
where the vacuum contribution has already been subtracted. 
By assuming that $f(R)$ admits Schwarzschild as a solution \cite{Dyer2008} and that $f(0) = 0$, as it is most otften the case, the Euclidean action on shell simply acquires a constant factor $f'(0)$ with respect to the GR case. The previous computations then remain unaltered, given the same choice of vacuum state, and the thermodynamic quantities 
\begin{equation}
    \begin{aligned}
        &F = f'(0)\frac{\beta}{2k},\\
        &E = f'(0) \frac{\beta}{k},\\
        &\mathcal{S} = f'(0) \frac{\beta^2}{2k}.
    \end{aligned}
    \label{eq: thermodynamic quantities for BH in f(R) with delta R = 0 GHY}
\end{equation}
immediately follow. Importantly, the expression obtained for $S$ corresponds to what is found by applying Wald's Noether charge approach to $f(R)$ gravity \cite{Briscese2008BHentropy}. In \cite{Dyer2008} this matching is viewed as a motivation to consider $\delta R|_\mathcal{\partial M} = 0$ as the correct additional boundary condition.

\section{More general GHY terms}
\label{sec: More general GHY terms}
The generalized power law condition on the scalar curvature proposed in \cite{Scali2026GeneralizedGHY} is now considered
\begin{equation}
    \delta R|_{\partial \mathcal{M}} = \alpha K^r \delta K,\,\,\,\, \alpha = \alpha(y^a),\,\,\,\,r \in \mathbb{R},
    \label{eq: power law boundary condition}
\end{equation}
with $\alpha$ having the dimensions of a length to the power $r-1$.
The corresponding GHY term has been explicitly found in \cite{Scali2026GeneralizedGHY} and contributes to the Euclidean action as 
\begin{equation}
\begin{aligned}
    &S_E^f = \frac{1}{k} \int_\mathcal{\partial M} d^3y \sqrt{h} \sum_{n = 1}^\infty c_n f^{(n)}(R)K^{n+(n-1)r}\\
    &c_n = (-1)^n\frac{\alpha^{n-1}}{(1+r)^n}\frac{\Gamma\left(\frac{1}{1+r}\right)}{\Gamma\left(\frac{1}{1+r} + n\right)},
    \label{eq: Euclidean action from generalized GHY term in f(R)}
\end{aligned}
\end{equation}
for $r \neq -1$; and as 
\begin{equation}
\begin{aligned}
    &S_E^f = -\frac{1}{k} \int_\mathcal{\partial M} d^3y \sqrt{h} K \sum_{n = 1}^\infty c_n f^{(n)}(R),\\
    &c_n = (-\alpha)^{n-1},
\end{aligned}
\end{equation}
for $r = -1$. In both cases, a spacelike normal vector to the boundary is assumed. As argued in \cite{Scali2026GeneralizedGHY}, the values of $r$ such that $r = -1 - \frac{1}{m},\,\, m\in \mathbb{N}$, should be discarded; hence, in the following we will consider $r$ taking values in $\mathbb{R}/\{-1-1/m|\, m\in \mathbb{N}\}$. The GHY term (\ref{eq: Euclidean action from generalized GHY term in f(R)}) can be analytically continued to complex $R$ and $K$ and written in terms of a suitable transform, see Appendix \ref{sec: A useful transform}. Also, notice how for $\alpha \equiv 0$ in Eq.\ (\ref{eq: power law boundary condition}) the usual condition $\delta R|_\mathcal{\partial M} = 0$ is recovered. To allow explicit computations, in the following the function $\alpha$ is restricted to be constant on the boundary, $\alpha \equiv \text{const} \in \mathbb{R}$.

\subsection{The case $r\neq -1$}
For Schwarzschild solution, the GHY term contributes to the Euclidean action as
\begin{equation}
    S_E^{f,Sch} = \frac{1}{k} \sum_{n = 1}^\infty c_n f^{(n)}(0)\int_\mathcal{\partial M} d^3y \sqrt{h}K^{n+(n-1)r};
\end{equation}
that is, by inserting Eq.\ (\ref{eq: extrinsic curvature for r = R boundary in Schwarzschild}) and performing the integrations 
\begin{multline}
     S_E^{f,Sch}= \frac{1}{k} \sum_{n = 1}^\infty c_n f^{(n)}(0)4\pi \beta \mathcal{R}^{2-n-(n-1)r} \\\times
     \sqrt{1-\frac{2MG}{\mathcal{R}}} \left[\frac{1}{\sqrt{1-\frac{2MG}{\mathcal{R}}}}\left(2- \frac{3MG}{\mathcal{R}}\right)\right]^{n+(n-1)r}.
\end{multline}
As before, the total Euclidean action is regularized by subtracting the contribution of the vacuum state
\begin{equation}
\begin{aligned}
    S_E^f &= S_E^{f,Sch} - S_E^{f,0} \\ &=\frac{1}{k} \int_\mathcal{\partial M} d^3y \sqrt{h} \sum_{n = 1}^\infty c_n f^{(n)}(R)\left(K^{n+(n-1)r} - K_0^{n+(n-1)r}\right);
\end{aligned}
\end{equation}
which, after inserting Eq.\ (\ref{eq: extrinsic curvature for r = R boundary in R2 x S2}) and the integrations, reads 
\begin{equation}
    S_E^{f,0} = -\frac{4\pi \beta}{k}\sum_{n = 1}^\infty c_n 2^{n+(n-1)r} f^{(n)}(0)\sqrt{1-\frac{2MG}{\mathcal{R}}}\mathcal{R}^{2-n-(n-1)r}.
\end{equation}
Putting the two contributions together 
\begin{multline}
S_E^f = \frac{4\pi \beta}{k}\sum_{n = 1}^\infty c_n 2^{n+(n-1)r} f^{(n)}(0)\mathcal{R}^{2-n-(n-1)r}\sqrt{1-\frac{2MG}{\mathcal{R}}}\\
    \times \left\{\left[\frac{1}{\sqrt{1-\frac{2MG}{\mathcal{R}}}}\left(1-\frac{3MG}{2\mathcal{R}}\right)\right]^{n+(n-1)r}-1\right\},
\end{multline}
and considering the large $\mathcal{R}$ limit of interest 
\begin{equation}
    S_E^f \simeq -\frac{\beta^2}{2k}\sum_{n = 1}^\infty [n+(n-1)r]c_nf^{(n)}(0)\left(\frac{\mathcal{R}}{2}\right)^{(1-n)(r+1)}.
    \label{eq: Euclidean action for power law ghy in the large R limit}
\end{equation}
Notice that the first term in the series gives the usual result $\sim f'(0)\frac{\beta^2}{2k}$. The thermodynamic quantities read 
\begin{equation}
    \begin{aligned}
        &F = -\frac{\beta}{2k}\lim_{\mathcal{R}\to\infty}\sum_{n = 1}^\infty [n+(n-1)r]c_nf^{(n)}(0)\left(\frac{\mathcal{R}}{2}\right)^{(1-n)(r+1)},\\
        &E = -\frac{\beta}{k}\lim_{\mathcal{R}\to\infty}\sum_{n = 1}^\infty [n+(n-1)r]c_nf^{(n)}(0)\left(\frac{\mathcal{R}}{2}\right)^{(1-n)(r+1)},\\
        &\mathcal{S} = -\frac{\beta^2}{2k}\lim_{\mathcal{R}\to\infty}\sum_{n = 1}^\infty [n+(n-1)r]c_nf^{(n)}(0)\left(\frac{\mathcal{R}}{2}\right)^{(1-n)(r+1)}.
    \end{aligned}
    \label{eq: thermodynamic quantities for BH in f(R) with power law GHY}
\end{equation}
For all of them, the first term in the series gives the result in Eqs.\ (\ref{eq: thermodynamic quantities for BH in f(R) with delta R = 0 GHY}).

The convergence of the limit $\mathcal{R}\to \infty$ depends upon the factor $r$. By keeping the relevant terms, the series (\ref{eq: Euclidean action for power law ghy in the large R limit}) reads
\begin{multline}
    S_E^f\propto \frac{\mathcal{R}^{r+1}}{\alpha}\sum_{n = 1}^\infty \left(n - \frac{r}{1+r}\right)\left[-\frac{\alpha}{1+r}\left(\frac{2}{\mathcal{R}}\right)^{r+1}\right]^n\\\times\frac{1}{\Gamma\left(n + \frac{1}{1+r}\right)}f^{(n)}(0).
\end{multline}
This can be seen as a power series $\sum\limits_na_nx^n$ in $x = \left(\frac{2}{\mathcal{R}}\right)^{r+1}$. Let us assume that there exist two dimensional real constants $M,L > 0$ so that $\sup\limits_{I(0,\rho)}|f^{(n)}|\leq ML^nn!$, $\forall n$.
Since $f^{(n)}(R)$ has dimensions $[f^{(n)}(R)] = l^{2n-2}$, the constants $M,L$ can be taken with dimensions $[L] = \frac{1}{[M]} = l^2$, $l$ being a length. This is a sufficient condition for the convergence of the Taylor series of $f(R)$ in $R = 0$, with convergence radius given by $\min\left(\rho,\frac{1}{L}\right)$, \cite{Giusti2003}. The notation $I(0,\rho)$ indicates the interval of radius $\rho$ centered at the origin. then the series converges $\forall x \in I(0,\rho_c),\, \forall \rho_c < L_c$, with $L_c$ given by \cite{Giusti2003}
\begin{equation*}
\begin{aligned}
    L_c^{-1} &\equiv \lim_{n\to \infty}(|a_n|)^{\frac{1}{n}}\\ &= \lim_{n\to \infty} \left(\frac{\mathcal{R}^{r+1}}{\alpha}\right)^\frac{1}{n} n^{\frac{2}{n}}\left|\frac{\alpha}{1+r}\right|M^{\frac{1}{n}}L = \left|\frac{\alpha}{1+r}\right| L.
    \end{aligned}
\end{equation*}
If a stronger condition holds for $f$: $\sup\limits_{I(0,\rho)}|f^{(n)}|\leq ML^n$, $\forall n$, which is a sufficient condition for the convergence of the Taylor series of $f(R)$ in $I(0,\rho)$, then 
\begin{equation*}
    L_c^{-1} = \lim_{n\to \infty} \left(\frac{\mathcal{R}^{r+1}}{\alpha}\right)^\frac{1}{n}  n^\frac{2}{n}\left|\frac{\alpha}{1+r}\right|\frac{M^\frac{1}{n}L}{(n!)^\frac{1}{n}} = 0,
\end{equation*}
and the series converges $\forall x \in I(0,\rho_c),\, \forall \rho_c < +\infty$. To prove the result, recall that $\lim\limits_{n\to\infty}n^\frac{1}{n} = 1$, and use Stirling $\log$-approximation, $\log n! = n\log(n) - n + \mathcal{O}(\log(n))$, to obtain $\lim\limits_{n\to \infty}(n!)^{-\frac{1}{n}} = \lim\limits_{n\to \infty}\exp\left(-\frac{\log(n!)}{n}\right)$ = 0. In both cases, the series is uniformly convergent in $I(0,\rho_c)$ and the limit $\mathcal{R}\to \infty$ can be performed inside the series, provided that the limiting point is inside the convergence domain. 

If $r > -1$, $\lim\limits_{\mathcal{R}\to \infty}\left(\frac{2}{\mathcal{R}}\right)^{r+1} = 0$, which is always in the convergence interval. Taking the limit in Eq.\ (\ref{eq: Euclidean action for power law ghy in the large R limit}), only the first term ($n = 1$) is non-vanishing and the results of Sec.\ \ref{sec: $f(R)$ gravity} are recovered. Importantly, the thermodynamic quantities do not suffer any correction with respect to Eqs.\ (\ref{eq: thermodynamic quantities for BH in f(R) with delta R = 0 GHY}). 

If $r < -1$, $\lim\limits_{\mathcal{R}\to +\infty}\left(\frac{2}{\mathcal{R}}\right)^{r+1} \to \infty$, which is not in any finite convergence domain. In this case, notice how the terms $n>1$ in the series are individually divergent for $\mathcal{R}\to +\infty$; therefore, even in case of an $f(R)$ for which the series is truncated (e.g.\ $f(R)\sim R^k$) the corrections to the Euclidean action and the thermodynamic quantities, Eqs.\ (\ref{eq: thermodynamic quantities for BH in f(R) with delta R = 0 GHY}), would be divergent. This is linked to the fact that $\lim\limits_{\mathcal{R}\to +\infty}K = 0$, but the power law boundary condition (\ref{eq: power law boundary condition}) becomes ill defined in this limit if $r+1 <0$. That said, a deeper investigation of this case should be conducted by adopting the analytic continuation of the GHY term and using the transform presented in Appendix \ref{sec: A useful transform}.

\subsection{The case $r= -1$}
For $r = -1$ the computation drastically simplifies, as the Euclidean action just acquires a factor $\sum\limits_{n= 1}^{+\infty}(-\alpha)^{n-1}f^{(n)}(0)$ with respect to the GR case
\begin{equation}
    S_E^f = \frac{\beta^2}{2k}\sum_{n= 1}^{+\infty}(-\alpha)^{n-1}f^{(n)}(0),
    \label{eq: Euclidean action for Sch in f(R) with power law bc and r = -1}
\end{equation}
and the thermodynamic quantities acquire the same factor 
\begin{equation}
    \begin{aligned}
        &F = \frac{\beta}{2k}\sum\limits_{n= 1}^{+\infty}(-\alpha)^{n-1}f^{(n)}(0),\\
        &E = \frac{\beta}{k}\sum\limits_{n= 1}^{+\infty}(-\alpha)^{n-1}f^{(n)}(0),\\
        &\mathcal{S} =\frac{\beta^2}{2k}\sum\limits_{n= 1}^{+\infty}(-\alpha)^{n-1}f^{(n)}(0).
    \end{aligned}
    \label{eq: thermodynamic quantities for BH in f(R) with power law GHY with r = -1}
\end{equation}
Since it is assumed that $f(0)= 0$, the series can be written in a very convenient and compact form. The Euclidean action can be rewritten as
\begin{equation}
    S_E^f = -\frac{\beta^2}{2k\alpha}\sum_{n= 0}^{+\infty}(-\alpha)^{n}f^{(n)}(0).
    \label{eq: eq: Euclidean action for Sch in f(R) with power law bc and r = -1 employing f(0) = 0}
\end{equation}
Multiplying and dividing by the factor $n!$ and using that $n! = \int_0^{+\infty}dt e^{-t}t^n$
\begin{equation}
\begin{aligned}
    S_E^f &= -\frac{\beta^2}{2k\alpha} \int_0^{+\infty} dt e^{-t} \sum_{n = 0}^{+\infty} \frac{(-\alpha t )^n}{n!}f^{(n)}(0)\\  &=-\frac{\beta^2}{2k\alpha} \int_0^{+\infty} dt e^{-t}f(-\alpha t) \\&=-\frac{\beta^2}{2k\alpha^2}\text{sgn}(\alpha)\int_0^{+\infty} dt e^{-\frac{t}{|\alpha|}}f(- t\cdot\text{sgn}(\alpha)),
\end{aligned}
\end{equation}
where sgn() stands for the sign function.
By defining the \Say{sign-dependent} Laplace transform 
\begin{equation}
    \mathcal{L}^{\text{sgn}}_f\left(s\right) \equiv \text{sgn(s)}\int_0^{+\infty} dt e^{-|s|t}f(-t\cdot \text{sgn(s)}),
\end{equation}
the Euclidean action can be compactly written as 
\begin{equation}
    S_E^f =  -\frac{\beta^2}{2k\alpha^2}\mathcal{L}^{\text{sgn}}_f\left(\frac{1}{\alpha}\right)
    \label{eq: Euclidean action for Sch in f(R) with power law bc and r = -1 written as Laplace transform}
\end{equation}
The thermodynamic quantities can therefore be rewritten in terms of the Laplace transform
\begin{equation}
    \begin{aligned}
        &F = -\frac{\beta}{2k\alpha^2}\mathcal{L}^{\text{sgn}}_f\left(\frac{1}{\alpha}\right),\\
        &E = -\frac{\beta}{k\alpha^2}\mathcal{L}^{\text{sgn}}_f\left(\frac{1}{\alpha}\right),\\
        &\mathcal{S} = -\frac{\beta^2}{2k\alpha^2}\mathcal{L}^{\text{sgn}}_f\left(\frac{1}{\alpha}\right).
    \end{aligned}
    \label{eq: thermodynamic quantities for BH in f(R) with power law with r = -1 written as Laplace transform}
\end{equation}

The representation in Eqs. \eqref{eq: Euclidean action for Sch in f(R) with power law bc and r = -1 written as Laplace transform} - \eqref{eq: thermodynamic quantities for BH in f(R) with power law with r = -1 written as Laplace transform} requires some comments  concerning convergence. In particular, the series entering Eq.\ \eqref{eq: Euclidean action for Sch in f(R) with power law bc and r = -1} is not an ordinary Taylor expansion, since the derivatives $f^{(n)}(0)$ are not accompanied by the corresponding factorial suppression. Analyticity of $f(R)$ around $R=0$ alone is therefore not sufficient to guarantee convergence of the series for finite $\alpha$. Hence, the Laplace representation should consequently be understood under the additional assumption that the series admits a consistent resummation and that the interchange between summation and integration is allowed. 

For example, if the $f^{(n)}$'s satisfy the strong condition $\sup\limits_{I(0,\rho)}|f^{(n)}|\leq ML^n$, $\forall n$, then
\begin{equation*}
    \sum_{n= 0}^{+\infty}(-\alpha)^{n}f^{(n)}(0) < M\sum_{n= 0}^{+\infty}(|\alpha|L)^n.
\end{equation*}
Therefore, the series (\ref{eq: eq: Euclidean action for Sch in f(R) with power law bc and r = -1 employing f(0) = 0}) is absolutely convergent if $L < \frac{1}{|\alpha|}$, \cite{Giusti2003}.

Importantly, the $r = -1$ case is the only one providing finite non-trivial corrections to the formulae in Eqs.\ (\ref{eq: thermodynamic quantities for BH in f(R) with delta R = 0 GHY}).

\section{An explicit example}
\label{sec: An explicit example}
As a concrete application, let us consider the simple case of an integer power law correction to the Einstein-Hilbert action 
\begin{equation}
    f(R) = R + \frac{a}{\lambda!}R^\lambda,\,\, \lambda \geq 2\in \mathbb{N},\,\, a \in \mathbb{R},
    \label{eq: f(R) involving an integer power law correction to EH action}
\end{equation}
with $a$ having the dimensions of a length to the power $2\lambda -2$. This also encompasses the important Starobinsky case, for $\lambda = 2$. The Euclidean action reads
\begin{equation}
    S_E^f  = \frac{\beta^2}{2k} - a\frac{\beta^2}{2k}[\lambda+(\lambda-1)r]c_\lambda\left(\frac{\mathcal{R}}{2}\right)^{(1-\lambda)(r+1)}.
\end{equation}
As before, if $r >-1$ the correction is vanishing in the limit $\mathcal{R}\to \infty$, while it is divergent for $r < -1$. If $r = -1$, the correction is finite and reads
\begin{equation}
    S_E^f = \frac{\beta^2}{2k} + (-\alpha)^{\lambda-1}a\frac{\beta^2}{2k} = \frac{\beta^2}{2k} [1+a(-\alpha)^{\lambda-1}].
\end{equation}
The quantities in Eq.\ (\ref{eq: thermodynamic quantities for BH in f(R) with delta R = 0 GHY}) are all corrected by the factor $1+a(-\alpha)^{\lambda-1}$; namely 
\begin{equation}
    \begin{aligned}
        &F = [1+a(-\alpha)^{\lambda-1}]\frac{\beta}{2k},\\
        &E = [1+a(-\alpha)^{\lambda-1}] \frac{\beta}{k},\\
        &\mathcal{S} = [1+a(-\alpha)^{\lambda-1}] \frac{\beta^2}{2k}.
    \end{aligned}
    \label{eq: thermo quantities for r = -1 and power law f(R) case}
\end{equation}
In the next section, the results obtained so far are discussed in connection with the usual case of Eqs.\ (\ref{eq: thermodynamic quantities for BH in f(R) with delta R = 0 GHY}) and Wald's entropy formula. 

\section{Discussion and perspectives}
\label{sec: Discussion and perspectives}
In this work, black hole thermodynamics was studied under generalized boundary conditions in $f(R)$ gravity. The rationale is that the GHY terms corresponding to a set of boundary conditions change the gravitational Euclidean action and, in turn, can affect the laws of black hole thermodynamics. 

The importance of reproducing some of the established features of the thermodynamics of BH systems (most notably, the area law) even in extended gravity theories was outlined in the introduction. It was argued how the canonical Euclidean route to the computation of the thermodynamic laws makes crucial a proper definition of the Euclidean action, especially of the so-called GHY boundary terms, since the bulk part is usually vanishing on BH solutions. Particularly in the case of higher-derivative gravity theories where a natural choice of boundary conditions is not available, all this motivates the synergic study of surface terms and their implications on BH thermodynamics. This was the aim of the present work for the boundary conditions introduced in \cite{Scali2026GeneralizedGHY} for $f(R)$ gravity.

The typical Gibbons-Hawking computation \cite{Gibbons1977, Witten2024IntroductionBHThermo} of the thermodynamic quantities for a Schwarzschild BH in GR was reviewed in Sec.\ \ref{sec: General relativity}, Eqs.\ (\ref{eq: Euclidean action for Schwarzschild in GR}) - (\ref{eq: thermodynamic quantities for Schwarzschild in GR}), showing the importance of a proper definition of vacuum state to regularize the Euclidean action. In Sec.\ \ref{sec: $f(R)$ gravity}, the computation was extended to $f(R)$ gravity with $\delta R|_\mathcal{\partial M} = 0$, the boundary condition usually adopted to ensure a well-posed action principle \cite{Dyer2008}. Specifically, the expressions (\ref{eq: thermodynamic quantities for BH in f(R) with delta R = 0 GHY}) were found assuming a Schwarzschild solution and $f(0) = 0$. 

In Sec.\ \ref{sec: More general GHY terms}, the generalized power law condition on the scalar curvature proposed in \cite{Scali2026GeneralizedGHY} was finally considered, Eq.\ (\ref{eq: power law boundary condition}). The same computation was performed for the exponent $r$ in \st{the disjoint interval $(-\infty, - 2)\, \cup\, [-1, +\infty)$} $\mathbb{R}/\{-1-1/m|\, m\in \mathbb{N}\}$, treating separately the case $r = -1$. For $r \neq -1$, the Euclidean action can be expressed as a power series in the boundary radius, Eq.\ (\ref{eq: Euclidean action for power law ghy in the large R limit}), whose convergence domain is determined by the analytical properties of the $f$. The thermodynamic quantities are then obtained by pushing the boundary to spacelike infinity, Eqs.\ (\ref{eq: thermodynamic quantities for BH in f(R) with power law GHY}). In this limit, it was shown how the corrections to the usual expressions (\ref{eq: thermodynamic quantities for BH in f(R) with delta R = 0 GHY}), respectively, vanish for $r > -1$ and diverge for $r <-1$. This is compatible with the fact that, in the limit of $\partial \mathcal{M}$ to spacelike infinity, the trace of the extrinsic curvature is vanishing and makes the power law condition (\ref{eq: power law boundary condition}) either ill defined, for $r <-1$, or approaching the usual case $\delta R|_\mathcal{\partial M} = 0$, for $r > -1$. On the other hand, the case $r = -1$ immediately provides finite non-trivial corrections, Eqs.\ (\ref{eq: Euclidean action for Sch in f(R) with power law bc and r = -1}) - (\ref{eq: thermodynamic quantities for BH in f(R) with power law GHY with r = -1}) or (\ref{eq: Euclidean action for Sch in f(R) with power law bc and r = -1 written as Laplace transform}) - (\ref{eq: thermodynamic quantities for BH in f(R) with power law with r = -1 written as Laplace transform}). As an example of application, in Sec.\ \ref{sec: An explicit example} the machinery was applied to the $f(R)$ in Eq.\ (\ref{eq: f(R) involving an integer power law correction to EH action}), involving an integer power law correction to the Einstein-Hilbert action, and confirmed the general conclusions of the previous analysis. 

We further explored a point related to the thermodynamic interpretation of the finite corrections obtained for $r=-1$. The generalized boundary condition in Eq.\ (\ref{eq: power law boundary condition}) also modifies the boundary data defining the variational problem. Consequently, the thermodynamic potential extracted from Eqs. (\ref{eq: Euclidean action for Sch in f(R) with power law bc and r = -1}) and (\ref{eq: Euclidean action for Sch in f(R) with power law bc and r = -1 written as Laplace transform}) need not, \emph{a priori}, correspond to the same gravitational ensemble as that associated with the standard boundary condition $\delta R|_{\partial\mathcal{M}}=0$. In particular, the energy inferred from the Euclidean action through Eqs.  (\ref{eq: thermodynamic quantities for BH in f(R) with power law GHY with r = -1}) or (\ref{eq: thermodynamic quantities for BH in f(R) with power law with r = -1 written as Laplace transform}) should be regarded as the internal energy associated with the generalized boundary value problem and need not automatically coincide with the standard asymptotic mass. Accordingly, one should distinguish  modifications of the entropy from possible ensemble dependent boundary contributions,  particularly relevant when comparing the Euclidean result with Wald's Noether charge entropy.

From the discussion above, the $r=-1$ case emerges as the most interesting sector, since it produces finite and nonvanishing corrections to the standard thermodynamic relations in Eq.\ \eqref{eq: thermodynamic quantities for BH in f(R) with delta R = 0 GHY}. From the viewpoint of the variational principle, this case corresponds to taking the variation of the scalar curvature at the boundary to be proportional to the logarithmic variation of the trace of the extrinsic curvature. If the corrections obtained in Eqs.\ \eqref{eq: thermodynamic quantities for BH in f(R) with power law GHY with r = -1} and \eqref{eq: thermodynamic quantities for BH in f(R) with power law with r = -1 written as Laplace transform} are interpreted as pure modifications of the BH entropy, they do not coincide with the standard Wald's formula, which exactly provides Eq.\ \eqref{eq: thermodynamic quantities for BH in f(R) with delta R = 0 GHY}. Such difference may indicate that the generalized boundary conditions define a thermodynamic ensemble inequivalent to the standard one, or just provide a modification of the intrinsic BH entropy. Alternatively, it may express a criterion constraining the physical admissibility of the $r=-1$ boundary condition itself.

The equivalence between the Euclidean and Noether charge approaches established by Iyer and Wald \cite{Iyer1995Comparison} relies on a definite choice of boundary data for the metric field \cite{Dyer2008} and it is confirmed by the Euclidean procedure in the usual $\delta R|_\mathcal{\partial M} = 0$ case. Notice that such condition is automatically included in the requirement of asymptotic flatness, which is indeed a condition on the metric alone, when the boundary is moved to spacelike infinity. Instead, the present construction explicitly enlarges the admissible boundary variations of the scalar curvature, which may ($r>-1$) or may not ($r <-1$) reduce asymptotically to $\delta R|_\mathcal{\partial M} = 0$ and, in turn, may or may not reproduce Wald's result. Asking whether there exists a class of $f(R)$'s for which the metric variation converges on Schwarzschild solution, when constrained by asymptotically finite scalar curvature variations ($r = -1$), is probably another way of framing the mismatch with Wald's result. 

To sum up, there are three possible interpretations of the results concerning the $r = - 1$ case. The first is, naturally, that the corresponding finite change in the BH entropy expression is actually consequence of a change in the thermodynamic ensemble defined by the new boundary condition. Since the ensemble of a BH system is typically characterized by its ADM mass - or more generally, the Hamiltonian charge - held fixed, the computation of this quantity becomes important for a correct interpretation. Specifically, a shift in this charge consistent with the thermodynamic internal energy would support this first interpretation, and potentially establish a correspondence between the generalized boundary conditions and the thermodynamic ensembles. On the other hand, finding no change in the ADM mass with respect to the usual $\delta R|_\mathcal{\partial M} = 0$ case would leave open the possibility of a genuine geometric entropy modification -  or entropy prescription - which would be the second interpretation. We stress, however, that even after computing the conserved charge, a definitive answer would require a much more thorough investigation, as the result would suggest a deeper relation between the internal BH degrees of freedom and the boundary conditions. The last possibility is more directly related to the discrepancy with Wald's entropy formula. In this respect, it should be thoroughly investigated how the generalized boundary conditions relate with the hypothesis of Wald's theorem. If the latter can be extended to the present case, regardless of possible changes in the thermodynamic ensemble, the consistency with Wald's formula would translate into a selection rule for the admissible exponents in Eq.\ (\ref{eq: power law boundary condition}).

Letting these deep interpretational points aside, there is another observation emerging immediately from the example of Sec.~\ref{sec: An explicit example}, which is potentially worth of further investigation. In case, say, of Starobinsky inflation \cite{Starobinsky1980}, comparison of Eqs.\ (\ref{eq: thermodynamic quantities for Schwarzschild in GR}) and (\ref{eq: thermodynamic quantities for BH in f(R) with delta R = 0 GHY}) shows that there is no difference in the BH thermodynamic quantities with respect to a standard non-inflationary GR scenario. On the other hand, Eqs.\ (\ref{eq: thermo quantities for r = -1 and power law f(R) case}) clearly show that, in the $r = -1$ case, such quantities would be subject to inflation-induced finite corrections. In other words, within the scenario of generalized boundary conditions, a BH would have a richer spectrum of internal configurations in an inflationary environment, rather than in a late-times universe where GR is assumed. Unless the case $r = -1$ should be excluded, this would be a definite difference with respect to the usual case of Sec.\  \ref{sec: $f(R)$ gravity}, which could find application in the context of primordial black hole physics \cite{Martin2020}.

As argued in \cite{Belenchia2018higher}, boundary terms retain crucial information on the dynamical degrees of freedom in a field theory; hence, the choice of boundary terms can affect global physical quantities like the ADM mass or the BH entropy. In the present case, assessing possible physical insights hidden in the difference produced by the $r = -1$ case with Wald's entropy formula requires a deeper analysis. In this direction, the study of the Hamiltonian charge associated with the generalized variational problem, in comparison with the energy inferred from the Euclidean action, can provide strong indications. 

\begin{acknowledgments}
F.\ S.\ and S.\ L.\ C.\ wish to thank G.\ Bazzoni for a preliminary discussion on the mathematical properties of deformable boundaries. F.\ S.\ also thanks L.\ Amendola, J.\ Fabris, S.\ Liberati, and O.\ Zanusso for the chance to present preliminary versions of this work and useful discussions. F.\ S.\ is especially grateful to O.\ F.\ Piattella and A.\ Lapi for mentorship and invaluable help. F.\ S.\ further thanks the Insubria Theory Group, for many spontaneous exchanges, F.\ T.\ Falciano and L.\ F.\ O.\ Guimarães for interesting discussions. 
O.\ L.\  acknowledges K.\ F.\ Dialektopoulos, Y.\ Kurmanov, A.\ Paliathanasis and E.\ N.\ Saridakis  for discussions on the topic of this work.
\end{acknowledgments}

\bibliographystyle{ieeetr}
\bibliography{bibliography.bib}

\begin{appendix}
\section{A useful transform}
\label{sec: A useful transform}
Let us consider a function $f$ analytic at $z=0$ with a given radius of convergence. We consider its functional transform $f^{[\beta]}$ defined by
\begin{align}
    f^{[\beta]}(z):=\sum_{n=0}^\infty \frac {\Gamma(\beta)}{\Gamma(\beta+n)} f^{(n)}(0) z^n,
\end{align}
where $\beta\in\mathbb C\backslash \{0,-1,-2,\ldots\}$. It is clear from the definition that it has the same convergence radius as $f$. In particular, for $\beta=1$, $f^{[1]}=f$ and the transform is the identity. Now, we can write
\begin{align}
 f^{[\beta]}(z)=&(\beta-1)\sum_{n=0}^\infty \frac {\Gamma(\beta-1)\Gamma(n+1)}{\Gamma(\beta+n)} f^{(n)}(0) \frac {z^n}{n!}
 \cr=&(\beta-1)\sum_{n=0}^\infty B(n+1,\beta-1) f^{(n)}(0) \frac {z^n}{n!},
\end{align}
where
\begin{align}
 B(x,y)=\int_{0}^1 t^{x-1}(1-t)^{y-1} dt=\frac {\Gamma(x)\Gamma(y)}{\Gamma(x+y)}
\end{align}
is the Euler Beta function. Thus,
\begin{align}
 f^{[\beta]}(z)=&(\beta-1)\int_0^1 \sum_{n=0}^\infty t^n (1-t)^{\beta-2} f^{(n)}(0) \frac {z^n}{n!} dt\cr
 =& (\beta-1) \int_0^1  (1-t)^{\beta-2} f(zt) dt.
\end{align}
This formula works for $Re(\beta)>1$, but we can find a formula valid for all allowed $\beta$'s as follows. 

Consider the complex plane with a cut along $[0,1]$. We fix the leaf by assuming that the phase of $z$ is zero along the upper edge of the cut. Consider the closed path $C$ starting from 0 and encircling $z=1$ counterclockwise. This can be considered as closed since $z^n=0$ in $z=0$. Then, 
\begin{align}
 (\beta-1)B(n+1,\beta-1)=\frac {\pi(\beta-1)}{\sin (\pi(\beta-1))} \frac 1{2\pi i} \oint_C dt\ t^n(t-1)^{\beta-2}.
\end{align}
This formula is valid for any non-integer $\beta$. However, for $\beta=1$ the factor simplifies and the integral is easily computed. For integer $\beta\geq 2$ the integral vanishes, and the formula is well defined under the limit $\beta=n+\epsilon$ for $\epsilon\to0$, reproducing the previous integral formula.\\
In conclusion, we get
\begin{align}
 f^{[\beta]}(z)=  \frac {\pi(\beta-1)}{\sin (\pi(\beta-1))} \frac 1{2\pi i} \oint_C (t-1)^{\beta-2} f(zt) dt.
\end{align}
On the same set of $\beta$, the transform is invertible. The inverse acts as
\begin{align}
 g_{[\beta]}(z)=\sum_{n=0}^\infty \frac {\Gamma(\beta+n)}{\Gamma(\beta)n!} g^{(n)}(0) \frac {z^n}{n!}.
\end{align}
It is convenient to rewrite it as
\begin{align}
 g_{[\beta]}(z)=&\frac 1{\Gamma(\beta)\Gamma(1-\beta)}\sum_{n=0}^\infty \frac {\Gamma(\beta+n)\Gamma(1-\beta)}{n!} g^{(n)}(0) \frac {z^n}{n!}\cr =&\frac {\sin {\pi\beta}}{\pi} \sum_{n=0}^\infty B(\beta+n,1-\beta) g^{(n)}(0) \frac {z^n}{n!}.
\end{align}
Again, we want to rewrite the Beta function
\begin{align}
 B(\beta+n,1-\beta) =\int_0^1t^{\beta+n-1}(1-t)^{-\beta} dt
\end{align}
as a contour integral valid for any $\beta$. Since now we have two branch points, we are tempted to use the Pochhammer contour. Nevertheless, we can notice that moving counterclockwise around $0$ or $1$ gives opposite phases. Thus, we don't need to consider a Pochhammer contour, and a Jordan contour $C^{-1}$ encircling both points counterclockwise is closed. We use the symbol $C^{-1}$ to mean that it is the path corresponding to the inverse of the transform, and not the inverse of the path that would be $-C$. If we fix the leaf by choosing the phase to be zero along the edge of the cut $[0,1]$, then, 
\begin{align*}
 \oint_{C^{-1}} dt\ t^{\beta+n-1}(1-t)^{-\beta}=&(e^{2i\pi\beta}-1) B(\beta+n,1-\beta)\cr =&2i e^{i\pi\beta} \sin (\pi\beta) B(\beta+n,1-\beta).
\end{align*}
We conclude that
\begin{align}
 g_{[\beta]}(z)=\frac 1{2\pi i} \oint_{C^{-1}} dt\ t^{\beta-1}(1-t)^{-\beta} g(zt).
\end{align}
This is well defined for all $\beta\in\mathbb C$, but for $\beta\equiv -m=0,-1,-2,\ldots$ it is not invertible. Indeed, for $\beta=-m$, we have
\begin{align}
\left. g_{[-m]}(z)=\frac 1{m!} \frac {d^m}{dt^m} \Big((1-t)^{m} g(zt)\Big)\right|_{t=0},
\end{align}
so, all analytic functions $g(z)$ with a zero of order at least $m+1$ in $z=0$ are in the kernel of the antitransform.\\
For all other values of $\beta$, $S^{-1}_\beta$ and $S_\beta$ are obviously the inverse of each other.\\
In order to connect this transform to \eqref{eq: Euclidean action from generalized GHY term in f(R)}, it is convenient to introduce the {\it shifted transform} as the transform of the function $f_R(z):=f(R+z)$:
\begin{align}
    f_R^{[\beta]}(z)&:=(f_{R})^{[\beta]}(z)\cr &=\frac {\pi(\beta-1)}{\sin (\pi(\beta-1))} \frac 1{2\pi i} \oint_C (t-1)^{\beta-2} f(R+zt) dt.
\end{align}
Thus,
\begin{align}
    S_E^f = \frac{1}{k} \int_\mathcal{\partial M} d^3y \sqrt{h}\frac 1{\alpha K^r}\left[f_R^{[\frac 1{r+1}]}\Big(-\alpha \frac {K^{r+1}}{r+1}\Big)-f(R)\right],
\end{align}
is the analytic continuation of Eq.\ \eqref{eq: Euclidean action from generalized GHY term in f(R)}. 
\end{appendix}

\end{document}